\documentclass[letterpaper,twocolumn,10pt]{article}
\usepackage{usenix}

\usepackage{tikz}
\usepackage{amsmath}

\usepackage{filecontents}

\usepackage[utf8]{inputenc}
\usepackage[english]{babel}

\usepackage{amsmath, amsfonts, amsthm,amssymb}
\usepackage{graphicx}
\usepackage{xcolor}
\usepackage{multirow}
\usepackage{booktabs}
\usepackage{enumitem}
\usepackage{float}
\usepackage{algorithm}
\usepackage{algorithmic}

\usepackage{textcomp}
\usepackage{listings}

\usepackage{pifont}
\usepackage{xspace}
\usepackage{tabularx}
\usepackage{verbatim}
\usepackage[normalem]{ulem}

\usepackage{xurl}      
\usepackage{hyperref}  
\hypersetup{breaklinks=true}

\lstdefinelanguage{json}{
  basicstyle=\ttfamily\small,
  numbers=left,
  numberstyle=\scriptsize,
  stepnumber=1,
  numbersep=8pt,
  showstringspaces=false,
  breaklines=true,
  frame=single,
  backgroundcolor=\color{gray!5},
  string=[s]{"}{"},
  stringstyle=\color{green!50!black},
  comment=[l]{//},
  commentstyle=\color{gray},
  morecomment=[s]{/*}{*/}
}

\lstdefinestyle{mystyle}{
    language=Python,
    backgroundcolor=\color{gray!10},   
    commentstyle=\color{green!50!black},
    keywordstyle=\color{blue},
    numberstyle=\tiny\color{gray},
    stringstyle=\color{red},
    basicstyle=\ttfamily\footnotesize,
    breaklines=true,
    captionpos=b,
    keepspaces=true,
    numbers=left,
    numbersep=5pt,
    showspaces=false,
    showstringspaces=false,
    showtabs=false,
    tabsize=2
}

\setlist[itemize]{noitemsep, topsep=2pt, leftmargin=*}

\newcommand{\Input}{\item[\textbf{Input:}]}
\newcommand{\Output}{\item[\textbf{Output:}]}

\newcommand{\mypara}[1]{\vspace{5pt}\noindent\textbf{#1}} 

\newcommand{\sysname}{\texttt{LLMXray}\xspace}

\newcommand{\rs}[1]{{\textcolor{red}{ruimin:#1}\xspace}}

\begin{document}

\date{}

\title{\Large \bf LLMXray: Automated Reconstruction of On-Device Foundation Models from Mobile Applications}
\author{
{\rm Mohammed Al Duniawi}\\
Florida International University
\and
{\rm Tushar Nayan}\\
Florida International University
\and
{\rm Ziqi Zhang}\\
University of Illinois Urbana-Champaign
\and
{\rm Yuede Ji}\\
The University of Texas at Arlington
\and
{\rm Ruimin Sun}\\
Florida International University
} 

\maketitle

\begin{abstract}
Large language models (LLMs), a prominent class of foundation models, are increasingly deployed on mobile devices, exposing locally deployed model artifacts and execution dependencies to adversaries who control the device. Existing mobile model extraction techniques cannot systematically recover modern LLM deployments because inference spans heterogeneous runtimes, dynamically materialized artifacts, tokenizers, prompts, and multi-stage execution pipelines.
We present \sysname{}, the first generalized framework for recovering the artifacts and execution dependencies needed to reconstruct executable on-device LLM deployments from Android applications.
\sysname{} introduces an \textit{On-device LLM Recovery Graph} to normalize framework-specific implementations and a \textit{Dependency-Guided Graph Recovery} technique that correlates static evidence with runtime observations to recover inference dependencies. In our large-scale study, \sysname{} dynamically recovered 1,403 distinct on-device LLMs from 110 applications, including deployments using Llama.cpp, LiteRT-LM, ONNX Runtime GenAI, and MNN. Dependency propagation and graph-guided expansion substantially improve recovery completeness and instrumentation efficiency, while the Recovery Graph generalizes to three held-out frameworks.
Our analysis further shows that existing protections remain predominantly code-centric and provide limited protection for LLM artifacts and execution dependencies once they are exposed during inference. Consequently, recovered deployments can be reconstructed for independent execution, exposing application-controlled instructions and inference parameters to unrestricted inspection, modification, and reuse.


\end{abstract}

\section{Introduction}
The rapid advancement of model compression and efficient inference runtimes has accelerated the deployment of large language models (LLMs) directly on end-user devices. Major technology companies and open-source communities have introduced optimized on-device runtimes and compressed model variants for smartphones and embedded devices, such as Gemini Nano~\cite{gemininano}, On-Device+ Adapter~\cite{apple_ondevice}, LLaMA 3~\cite{llama3}, and picoLLM~\cite{picollm}. By eliminating cloud dependency, on-device LLMs provide lower inference latency, offline execution, and improved privacy by keeping sensitive user data on the device. Consequently, on-device LLMs are becoming an increasingly important deployment paradigm for mobile AI applications.

This deployment model also introduces a fundamental security challenge. Unlike cloud-hosted models that remain under provider control, on-device LLMs are distributed as software artifacts residing on user-controlled devices, where they are directly accessible to potentially malicious users. These models represent valuable intellectual property, often requiring enormous computational resources, proprietary datasets, and extensive engineering effort to develop (e.g., large transformer models often incur thousands of GPU hours and curated datasets~\cite{brown2020language}). Successful extraction enables unauthorized redistribution, competitive reuse, and analysis of proprietary model implementations and safety mechanisms, creating both economic losses and new opportunities for subsequent attacks~\cite{tramer2016stealing,orekondy2019knockoff,oh2019towards}.

Although prior studies have explored model extraction attacks against mobile applications, their techniques primarily target small machine learning or deep learning models~\cite{xu2019first,sun2021mind,deng2022understanding}. They are limited in extracting modern on-device LLM deployments, where executable inference depends on multiple artifacts and runtime dependencies distributed across heterogeneous frameworks, including dynamically loaded models, tokenizers, prompt templates, and generation configurations.
These characteristics fundamentally change how models are packaged and executed, making existing extraction systems ineffective in practice. This raises an important security question: \textit{Can an attacker systematically reconstruct executable on-device LLM deployments from real-world Android applications?}

To answer this question, we present \sysname{}, the first generalized framework for systematically reconstructing on-device LLMs from real-world Android applications. \sysname{} is designed to support deployed LLMs across a range of inference frameworks and deployment pipelines. Instead of merely extracting individual artifacts (e.g., model weights, tokenizers, and prompts), \sysname{} reconstructs the dependencies required to reproduce the original inference pipeline, yielding an executable LLM deployment independent of the original application. Such executable reconstruction further exposes the recovered LLM to downstream attacks, including safety removal, malicious fine-tuning, and backdoor injection.


Its design is built on two key technical contributions. First, \sysname{} introduces an \textit{On-device LLM Recovery Graph}, a framework-independent abstraction that captures heterogeneous LLM deployments through a common set of semantic components and their dependencies. Second, \sysname{} introduces \textit{Dependency-Guided Graph Recovery}, which progressively instantiates the recovery graph by observing runtime dependencies and using them to guide instrumentation and candidate expansion, progressively recovering the dependencies required for executable LLM reconstruction.
Given an Android application, 
\sysname{} first analyzes its packaged artifacts, Java/Kotlin code, JNI interfaces, and native binaries through native-code demangling to identify candidate LLM components and execution functions. It then exercises the application under runtime instrumentation to observe how these candidates interact during model initialization and inference. Starting from the observed dependencies, \sysname{} follows producer--consumer relationships to identify additional components and dependencies relevant to inference. Finally, the recovered graph, artifacts, and runtime parameters provide the specification for manually reconstructing a standalone deployment, which we validate by executing it independently of the original application.

We evaluate \sysname{} on 38,412 Android applications from AndroZoo and 20 ground-truth applications collected from GitHub. Static analysis identifies 110 applications exposing evidence of on-device LLMs, while dynamic recovery expands the corpus to 1,403 distinct LLMs. Across the four primary reconstruction frameworks, \sysname{} recovers 1,066 models together with their tokenizers, prompt templates, configurations, and runtime libraries. Dependency propagation and graph-guided expansion improve dependency completeness to 51.79\% and overall recovery completeness to 65.08\%, while reducing runtime trace events to 1,599. We further evaluate the Recovery Graph on three held-out frameworks covering 13 applications and 56 models, where the graph captures 14/15 semantic nodes, 11/12 required dependencies, and all three end-to-end pipelines. Our analysis also reveals that existing protections are predominantly code-centric and provide limited protection for LLM artifacts and execution dependencies exposed during local inference.

More broadly, our findings expose a mismatch between conventional mobile software protection and the security requirements of on-device LLMs. Obfuscation, symbol stripping, licensing checks, customized runtimes, and application-level access barriers can increase the cost of automated recovery, but they do not directly protect the complete inference deployment once its required components are materialized in attacker-observable userspace. 

In summary, this work makes the following contributions:

\begin{itemize}

\item We formulate \textit{on-device LLM reconstruction} as the recovery of a complete executable deployment and characterize the artifacts and runtime dependencies required for mobile LLM inference.

\item We design \sysname{}, a generalized reconstruction framework that introduces an \textit{On-device LLM Recovery Graph} and \textit{Dependency-Guided Graph Recovery} to recover heterogeneous Android LLM deployments.

\item We conduct a large-scale empirical study of real-world on-device LLM deployments, evaluating recovery effectiveness, dependency-guided recovery, and the generality of the Recovery Graph across heterogeneous frameworks.

\item We characterize current protection practices for on-device LLMs and identify a gap between code-centric mobile defenses and protection of LLM-specific artifacts and execution dependencies.
\end{itemize}

\section{Background}\label{sec:background}


\mypara{Autoregressive LLM Inference.}
At a conceptual level, a standard autoregressive LLM inference workflow consists of five logical stages.
\textbf{Artifact acquisition}: the application locates or obtains the artifacts required for inference, such as model \textit{weights}, \textit{tokenizer}, \textit{prompt template}, and model/generation \textit{configurations}. These artifacts may be packaged with the application or downloaded and stored on-device at runtime.
\textbf{Model initialization}: the inference runtime loads the acquired model weights and configurations to construct an executable model instance.
\textbf{Input processing}: the application combines the user's input with the \textit{system prompt} and \textit{prompt template} to form the complete prompt, which is then tokenized into input token IDs according to the tokenizer vocabulary and tokenization rules.
\textbf{Autoregressive generation}: the runtime repeatedly executes the model to predict the next \textit{token}, updates runtime states such as the KV cache and token history, applies the configured token selection strategy, and terminates when a predefined stopping condition is satisfied.
\textbf{Output decoding}: the generated token IDs are converted back into text using the \textit{tokenizer vocabulary} and \textit{decoding rules} before being returned to the application. 
\textit{These five stages define the logical workflow from acquiring the required deployment artifacts to producing model output, independent of any mobile runtime or deployment framework.}






\mypara{Android Realization of the Inference Workflow.}
Although the execution workflow is logically uniform, Android applications realize each stage using different combinations of application code, JNI interfaces, native inference runtimes, and deployment artifacts. 
Rather than mapping one stage to one software component, each stage may span multiple execution layers. As illustrated in Table~\ref{tab:runtime-comparison1}, \textit{artifact acquisition (Stage 0)} obtains required model, tokenizer, prompt, and configuration artifacts from packaged resources, app-private storage, or runtime downloads. \textit{Model initialization (Stage 1)} then consumes these artifacts across Java/Kotlin, JNI, and native runtimes, while \textit{input processing (Stage 2)} combines application-side prompt construction with runtime tokenization. Likewise, \textit{autoregressive generation (Stage 3)} relies primarily on native runtimes but consumes runtime-specific generation configurations, and \textit{output decoding (Stage 4)} may execute in either the runtime or application depending on the deployment. Therefore, the execution of a logical stage \textit{cannot be recovered from any single file, library, or execution layer; instead, it must be reconstructed by correlating distributed implementation components and their dependencies.}

\begin{table*}[!h]

\caption{Representative deployment artifacts and implementation locations of common on-device LLM frameworks.}

\label{tab:runtime-comparison1}

\resizebox{\textwidth}{!}{
\begin{tabular}{l|cc|cc|cc|cc} 
\toprule

\multirow{2}{*}{\begin{tabular}[c]{@{}l@{}}
\textbf{Execution}\\
\textbf{Stage}
\end{tabular}} 
&
\multicolumn{2}{c|}{\textbf{llama.cpp}} &
\multicolumn{2}{c|}{\textbf{ONNX Runtime GenAI}} &
\multicolumn{2}{c|}{\textbf{LiteRT-LM}} &
\multicolumn{2}{c}{\textbf{MNN}} \\

&
Artifacts & Location &
Artifacts & Location &
Artifacts & Location &
Artifacts & Location
\\ \midrule

\begin{tabular}[c]{@{}l@{}}
\ding{172} Model\\
Initialization
\end{tabular}

& \texttt{model.gguf}
& \begin{tabular}[c]{@{}c@{}}
Java$\rightarrow$JNI\\
$\rightarrow$runtime
\end{tabular}

& \begin{tabular}[c]{@{}c@{}}
\texttt{model.onnx}\\
+ tensors
\end{tabular}
& \begin{tabular}[c]{@{}c@{}}
Java$\rightarrow$\\
runtime
\end{tabular}

& \texttt{model.litertlm}
& \begin{tabular}[c]{@{}c@{}}
Kotlin$\rightarrow$JNI\\
$\rightarrow$runtime
\end{tabular}

& \begin{tabular}[c]{@{}c@{}}
\texttt{llm.mnn}\\
+ weights
\end{tabular}
& \begin{tabular}[c]{@{}c@{}}
Java$\rightarrow$JNI\\
$\rightarrow$runtime
\end{tabular}
\\

\begin{tabular}[c]{@{}l@{}}
\ding{173} Input\\
Processing
\end{tabular}

& \begin{tabular}[c]{@{}c@{}}
GGUF chat temp-\\
late, tokenizer
\end{tabular}
& \begin{tabular}[c]{@{}c@{}}
Java+\\
runtime
\end{tabular}

& \begin{tabular}[c]{@{}c@{}}
\texttt{tokenizer.json},\\
chat template
\end{tabular}
& \begin{tabular}[c]{@{}c@{}}
Java+\\
runtime
\end{tabular}

& \begin{tabular}[c]{@{}c@{}}
tokenizer,\\
prompt template
\end{tabular}
& runtime

& \begin{tabular}[c]{@{}c@{}}
\texttt{tokenizer.txt},\\
template/config
\end{tabular}
& runtime
\\

\begin{tabular}[c]{@{}l@{}}
\ding{174} Autoregressive\\
Generation
\end{tabular}

& \begin{tabular}[c]{@{}c@{}}
sampling\\
config
\end{tabular}
& runtime

& \begin{tabular}[c]{@{}c@{}}
\texttt{genai\_}\\
\texttt{config.json}
\end{tabular}
& runtime

& \begin{tabular}[c]{@{}c@{}}
sampler\\
config
\end{tabular}
& runtime

& \texttt{config.json}
& runtime
\\

\begin{tabular}[c]{@{}l@{}}
\ding{175} Output\\
Decoding
\end{tabular}

& \begin{tabular}[c]{@{}c@{}}
GGUF vocab,\\
merge rules
\end{tabular}
& runtime

& \begin{tabular}[c]{@{}c@{}}
vocab,\\
decode rules
\end{tabular}
& runtime

& \begin{tabular}[c]{@{}c@{}}
tokenizer,\\
stop tokens
\end{tabular}
& runtime

& \texttt{tokenizer.txt}
& runtime
\\

\bottomrule
\end{tabular}
}

\scriptsize{
Note: Java for Java/Kotlin; 
\textbf{$\rightarrow$} indicates control transfer across layers, whereas 
\textbf{+} indicates that a logical inference stage is cooperatively 
implemented by multiple layers. 
Stage 0 (Artifact Acquisition) is omitted because it is the same across 
frameworks: deployment artifacts are either packaged with the application or 
downloaded and stored on-device at runtime.
}

\end{table*}

\mypara{Heterogeneous Mobile LLM Frameworks.} 
The distributed realization described above does not follow a fixed mapping between inference stages, artifacts, and Android implementation locations. Instead, this mapping varies across mobile LLM runtimes. For example, LLama.cpp embeds the chat template, tokenizer, vocabulary, and merge rules in GGUF, whereas ONNX Runtime GenAI uses separate model, tokenizer, and generation-configuration artifacts. LiteRT-LM relies on bundled \texttt{.litertlm} models and native runtime execution, while MNN uses separate model, weight, tokenizer, and configuration artifacts with inference implemented primarily in its native runtime.
Thus, the same logical inference stage may correspond to different files, APIs, and code across runtimes.
\textit{Reconstruction for execution must therefore reason about a functionally equivalent model deployment, not a collection of runtime-specific artifacts.}

\mypara{Static and Dynamic Evidence for LLM Reconstruction.} 
Reconstructing an executable on-device LLM requires correlating evidence from both the application package and its runtime execution. Static analysis can unpack APKs to identify candidate LLM artifacts (e.g., \texttt{GGUF}, \texttt{tokenizer.json}, prompt templates, and generation configurations), execution logic (e.g., model loading, artifact download, decryption, backend selection, and prompt construction), execution entry points (e.g., Java/Kotlin methods, JNI bindings, and native inference functions), and configuration constants (e.g., sampling parameters and model paths). However, static evidence alone is insufficient when artifacts are downloaded, encrypted, or materialized only at runtime, and cannot reliably determine which candidate artifacts and execution paths are actually used during inference.

Dynamic analysis complements static evidence by revealing concrete runtime behavior, such as the model and tokenizer actually loaded, Java-to-native invocations, instantiated model and context objects, generation parameters, generated token IDs, and output decoding. It can further resolve dynamically constructed paths and expose artifacts that are downloaded, decrypted, or otherwise materialized during execution. However, dynamic analysis is inherently workload-dependent and may miss dormant execution paths, alternative model variants, early initialization, or artifacts that are not exercised by the observed workload. Thus, \textit{static and dynamic analyses provide complementary evidence: static analysis identifies the possible components of an LLM deployment, while dynamic analysis reveals their concrete runtime dependencies and interactions.}

\section{Threat Model}\label{sec:threat}


\mypara{Adversary Model.} 
We consider an adversary who obtains an Android application containing an on-device LLM deployment and executes it on a rooted, user-controlled device. This assumption is consistent with the standard threat model adopted in Android reverse-engineering and software-protection research~\cite{sun2021mind, deng2022understanding, demistify2024}, where users ultimately control the hardware on which downloaded applications execute.



\mypara{Attacker capabilities.}
The adversary controls the Android execution environment and the workloads supplied to the application. Statically, the adversary can inspect application packages, native libraries, resources, and metadata to identify deployment artifacts and inference logic. Dynamically, root access enables the adversary to use publicly available instrumentation frameworks such as Frida~\cite{frida} to intercept Java/Kotlin method invocations and JNI transitions, instrument native inference libraries, monitor filesystem accesses, and inspect runtime objects and arguments. The adversary can execute arbitrary prompts, repeat inference under different workloads, and correlate observations across executions. Because the local inference pipeline ultimately executes in observable userspace, the adversary can inspect artifacts and intermediate representations materialized there during normal execution, including artifacts decrypted or unpacked by the application, without rewriting the application binary.

\mypara{Trusted boundary.}
The adversary cannot compromise hardware-backed isolation mechanisms, such as Trusted Execution Environments (TEEs) or secure enclaves, and therefore cannot observe model artifacts or intermediate states that remain exclusively within such protected environments. The adversary also cannot recover developer signing keys, access proprietary source code, or compromise remote servers providing cloud inference or auxiliary services. Software-only obfuscation, packing, or encryption is not considered a trusted boundary when the protected artifacts must be materialized in observable userspace for inference.

\mypara{Attack objective.}
The adversary seeks to transform the static and runtime observations available on the device into a complete local LLM deployment that executes independently of the original Android application. Recovery therefore requires not only obtaining individual artifacts, such as model weights and tokenizers, but also reconstructing the dependencies among artifacts, configuration, and execution components necessary for correct inference. We consider recovery successful when these components can be assembled into a standalone deployment that performs LLM inference without relying on the original application.


This work focuses \textit{exclusively on components required for local on-device LLM inference}. Cloud-hosted inference, retrieval systems, remote APIs, external tool execution, application business logic, user interfaces, and other functionality outside the local inference pipeline are outside our scope. Attacks that compromise hardware-backed isolation or expose assets that remain entirely in protected execution environments are also beyond the scope of this work.

\section{\sysname Design} \label{sec:design}
Recovering an executable on-device LLM deployment requires overcoming two fundamental challenges. First, heterogeneous inference frameworks expose different APIs, object models, and execution boundaries, making framework-specific extraction ineffective. Second, commercial applications frequently customize, wrap, or strip runtime interfaces, preventing direct identification of the functions implementing local inference. To address these challenges, \sysname{} decouples \textit{what} constitutes an executable deployment from \textit{how} it is implemented.

\begin{figure*}[!h]
    \centering
    \includegraphics[width=0.95\textwidth]{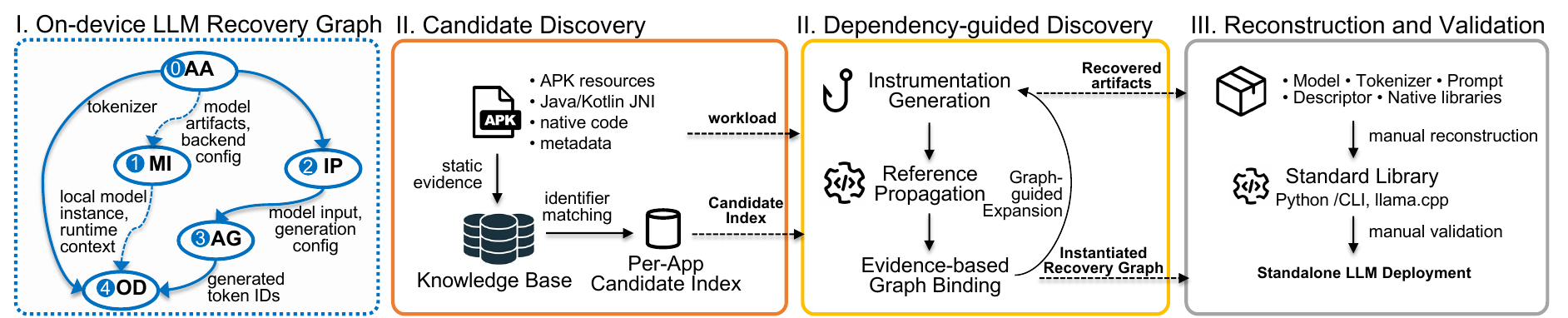}
    \caption{Overview of \sysname.}
    \label{fig:overview}
\end{figure*}

\subsection{System Overview}
Figure~\ref{fig:overview} illustrates the overall workflow of \sysname{}. Given a corpus of Android applications, \sysname{} first performs high-recall static candidate discovery to identify applications exhibiting evidence of on-device LLM execution. For each identified application, static evidence from packaged artifacts, Java/Kotlin code, JNI interfaces, native libraries, and metadata is matched against a knowledge base to construct a per-app Candidate Index. The index provides the initial artifacts, execution components, and metadata from which runtime recovery begins.
\sysname{} then performs \textit{Dependency-Guided Graph Recovery} which instruments the initial candidates, tracks runtime dependencies during representative inference workloads, and progressively binds observed components to the Recovery Graph. Unresolved graph requirements guide additional instrumentation in subsequent rounds until recovery reaches a fixed point.
Finally, the instantiated graph and recovered artifacts provide the specification needed to reconstruct and validate the LLM deployment independently of the original application.

The key to applying this workflow across heterogeneous frameworks is to define the recovery target independently of their concrete APIs and execution structures.

\subsection{On-device LLM Recovery Graph}

Although on-device LLM frameworks expose different APIs, artifact formats, and execution layers, they realize the same semantic inference workflow. \sysname therefore models the recovery target independently of framework-specific call graphs. The abstraction captures the semantic functions and deployment-parameter flows that must be recovered to reconstruct a runnable local inference pipeline.

\mypara{Design Principles.}
The graph follows three principles. First, it is \textbf{semantic}: nodes represent inference roles rather than concrete Java/Kotlin, JNI, or native functions. Second, it is \textbf{dependency-driven}: edges encode parameters produced by one semantic function and consumed by another. Third, it is \textbf{framework-independent}: the same node may be realized by different APIs, binaries, or execution layers across runtimes.

\mypara{Graph Definition.} We define the On-device LLM Recovery Graph as a directed edge-labeled graph
$G_R=(F_R,E_R)$, where each node $f\in F_R$ represents a semantic function required to recover and execute a local LLM deployment. Each directed edge $e=(f_i,P,f_j) \in E_R$ denotes that $f_i$ produces or resolves a deployment parameters $P$ that is subsequently consumed by $f_j$. Parameters may be persistent artifacts, such as model weights, tokenizer resources, prompt templates, and configuration files, or runtime-materialized values, such as model instances, execution contexts, model inputs, and decoded outputs. The direction of an edge expresses producer--consumer dependency rather than function-call direction.

The graph contains five semantic functions corresponding to the execution workflow defined in Section~\ref{sec:background}: \textit{Artifact Acquisition} (AA), \textit{Model Initialization} (MI), \textit{Input Processing} (IP), \textit{Autoregressive Generation} (AG), and \textit{Output Decoding} (OD).

\mypara{Recovery Dependencies.}
The graph distinguishes required dependency obligations from optional dependencies. Four obligations are required for executable inference: (1) input processing receives its required resources through either $\mathrm{MI}\rightarrow\mathrm{IP}$ or $\mathrm{AA}\rightarrow\mathrm{IP}$; (2) $\mathrm{MI}\rightarrow\mathrm{AG}$ transfers initialized model state; (3) $\mathrm{IP}\rightarrow\mathrm{AG}$ transfers processed model inputs and generation parameters; and (4) $\mathrm{AG}\rightarrow\mathrm{OD}$ transfers generated token information. We additionally model $\mathrm{AA}\rightarrow\mathrm{MI}$ and $\mathrm{MI}\rightarrow\mathrm{OD}$ as optional dependencies observed in some deployments.

Each dependency is instantiated using concrete producer--consumer evidence rather than merely observing both endpoint functions. For example, recovering MI and AG alone does not establish MI -> AG; \sysname{} must also recover the runtime parameter instance, such as a model or context reference, that propagates between their concrete implementations. The Recovery Graph therefore specifies both the semantic components and parameterized relationships that must be recovered, while permitting framework-specific implementations to realize the same logical dependency in different ways.

\mypara{Node Interfaces.} The incident edges of each semantic function define its recovery interface. For a node $f\in F_R$, let $In(f)=\{(f_i,P)\ |\ (f_i,P,f) \in E_R \}$ denote the deployment-parameter tuples produced by predecessor nodes and consumed by $f$, and let $Out(f)=\{(P,f_j)\ |\ (f,P,f_j) \in E_R \}$ denote the parameter tuples produced or resolved by f and consumed by successor nodes. 
These interfaces define the expected parameter evidence for each node and are later used to bind concrete execution components to semantic functions.

\mypara{Graph Instantiation.} An application instantiates a node $f$ when \sysname{} identifies concrete execution components and parameter evidence consistent with the interface of $f$. A required dependency is recovered when its semantic endpoints and the corresponding producer--consumer parameter evidence are observed; for the alternative input-processing obligation, recovering either MI -> IP or AA -> IP satisfies the requirement. Optional dependencies are recorded when observed but are not required for executable reconstruction. 

With the recovery target defined by \(G_R\), \sysname{} next identifies concrete application components that may instantiate its nodes and dependencies.

The Recovery Graph is not a call or control-flow graph: one semantic node may span multiple Java/JNI/native execution components, while wrappers and auxiliary functions need not appear as graph nodes. Instead, \(G_R\) specifies the semantic components and dependencies relevant to reconstruction.

\subsection{Candidate Discovery}\label{sec:candidate}
\sysname{} distinguishes \textit{execution components}, \textit{deployment artifacts}, and \textit{runtime references}. Execution components are Java/Kotlin methods, JNI interfaces, or native functions that may realize semantic graph nodes; deployment artifacts are persistent inference resources such as models, tokenizers, prompts, and configurations; and runtime references are concrete values, such as objects, pointers, buffers, file descriptors, and scalar parameters, observed during execution. Statically identified execution components, artifacts, and metadata form the initial \textit{recovery candidates}, while runtime references provide the parameter evidence used to establish dependencies.

To identify recovery candidates, \sysname{} combines a framework-specific Knowledge Base with a per-app Candidate Index. The Knowledge Base contains searchable identifiers derived from public documentation, runtime source code, model repositories, and sample applications, including API/function names, artifact formats, and metadata signatures. Static evidence from each unpacked application is matched against these identifiers to construct the Candidate Index that seeds runtime recovery.

\mypara{Knowledge Base Schema.} The Knowledge Base organizes framework-specific identifiers that can seed recovery without assuming that an identifier uniquely determines its runtime role. Each record contains an \texttt{identifier}, a \texttt{location}, a \texttt{semantic\_role}, and an optional \texttt{capture\_spec}. The \texttt{identifier} is a stable searchable signature, such as a function name, artifact extension, or metadata key; \texttt{location} specifies where the identifier can be observed, such as native code, Java/Kotlin code, a packaged file, or metadata. The \texttt{semantic\_role} records the graph role suggested by the identifier and is used only to seed candidate discovery; the final graph binding is established from runtime parameter and dependency evidence. For observable execution components, \texttt{capture\_spec} specifies the runtime references to capture from arguments, return values, or associated resource accesses.

The initial Knowledge Base contains identifiers for llama.cpp, LiteRT-LM, ONNX Runtime GenAI, and MNN, which were used during Recovery Graph construction. The Recovery Graph was defined and fixed using these frameworks. We later extend the Knowledge Base with identifiers for ExecuTorch, MediaPipe LLM Inference, and MLC to evaluate whether the graph generalizes to previously unseen frameworks (Section~\ref{sec:eval}).



\begin{lstlisting}[
  language=json,
  basicstyle=\ttfamily\scriptsize,
  numbers=none, frame=none, xleftmargin=2pt,
  aboveskip=3pt, belowskip=3pt, label={lst:kbschema}, caption={Knowledge Base Schema}]
{
  identifier: "llama_model_load_from_file",
  location: "code_native",
  semantic_role: "ModelInitialization",
  capture_spec: {
      argument_types: ["file_path", "native_pointer"],
      return_type: "native_pointer"    
  }
}
\end{lstlisting}

\mypara{Per-app Candidate Index Schema.}
For each application, static discovery materializes matched Knowledge Base records into a Candidate Index that serves as the interface between static discovery and runtime instrumentation. In addition to the matched \texttt{identifier}, \texttt{location}, \texttt{semantic\_role}, and \texttt{capture\_spec}, each entry records the associated \texttt{framework}, \texttt{container}, and concrete \texttt{target}. The \texttt{container} identifies the enclosing code module or packaged resource, whereas \texttt{target} identifies the concrete observation point within that container. Together, these fields specify how the instrumentation layer locates and observes each candidate. The resulting Candidate Index seeds runtime recovery; static evidence alone does not determine which candidates actually participate in inference or how they are connected.

\begin{lstlisting}[
  language=json,
  basicstyle=\ttfamily\scriptsize,
  numbers=none, frame=none, xleftmargin=2pt,
  aboveskip=3pt, belowskip=3pt, label={lst:cischema}, caption={Per-app Candidate Index Schema}]
{
  identifier: "llama_model_load_from_file",
  framework: "llama.cpp",
  location: "code_native",
  container: "libllama.so",
  target: "offset:0x81c20",
  semantic_role: "ModelInitialization",
  capture_spec: {}
}
\end{lstlisting}

\subsection{Dependency-Guided Graph Recovery}
\label{sec:dependency-graph-recovery}
Dependency-Guided Graph Recovery progressively instantiates $G_R$ through an iterative three-stage cycle. \textbf{(I) Instrumentation Generation} converts the current Candidate Index into hooks for observing candidate execution components and graph-relevant parameters. \textbf{(II) Reference Propagation} executes a representative inference workload and tracks how concrete runtime references propagate across functions, files, metadata, and execution layers. \textbf{(III) Graph Binding and Expansion} uses the resulting parameter and propagation evidence to instantiate semantic nodes and dependencies, then examines unresolved Recovery Graph requirements to identify additional candidates for the next round. Newly discovered candidates return to Stage~I, producing the cycle 
\text{Instrumentation Generation} ->
\text{Reference Propagation} ->
\text{Graph Binding and Expansion} ->
\text{Instrumentation Generation}.
The process terminates when neither the instantiated graph nor the candidate set changes, or when the configured round bound is reached.
Newly discovered candidates are instrumented in the next round, forming an iterative recovery cycle.

\mypara{Iterative Recovery.} 
Algorithm~\ref{alg:iterative-recovery} repeatedly executes the three recovery stages.
Starting from Candidate Index $C$, \texttt{GenerateInstrumentation} produces
instrumentation $H$. Each workload execution yields direct observations $O$,
propagated dependencies $D$, and runtime-discovered candidates
$C_{\mathrm{obs}}$. \texttt{EvidenceBasedBind} updates the instantiated graph
$\hat{G}_R$, while \texttt{GraphGuidedExpand} selects additional candidates
based on unresolved graph requirements. Newly selected candidates are
instrumented in the next round. Recovery stops when neither the graph nor the
candidate set changes, or when $R_{\max}$ is reached.

\begin{algorithm}[!h]
\caption{Dependency-Guided Graph Recovery}
\label{alg:iterative-recovery}
\begin{algorithmic}[1]

\Input Recovery Graph $G_R$, per-app Candidate Index $C$,
         workload $W$, round bound $R_{\max}$
\Output instantiated Recovery Graph $\hat{G}_R$

\STATE $\hat{G}_R \gets \emptyset$
\STATE $H \gets GenerateInstrumentation(C)$
\FOR{$r \gets 1$ \textbf{to} $R_{\max}$}
    \STATE $(O,D, C_{\mathrm{obs}}) \gets ObserveAndPropagate(W,H)$
    \STATE $\hat{G}_{\mathrm{prev}} \gets \hat{G}_R$
    \STATE $\hat{G}_R \gets EvidenceBasedBind(G_R,\hat{G}_R,O,D)$

    \STATE $C_{\mathrm{new}} \gets 
        GraphGuidedExpand( G_R,\hat{G}_R,C_{\mathrm{obs}},D)$ 
    \STATE $C_{\mathrm{new}} \gets C_{\mathrm{new}} \setminus C$ 
    \IF{$C_{\mathrm{new}}=\emptyset 
        \land \hat{G}_R=\hat{G}_{\mathrm{prev}}$} 
    \STATE \textbf{break} 
    \ENDIF 
    \STATE $C \gets C \cup C_{\mathrm{new}}$ 
    \STATE $H \gets H \cup GenerateInstrumentation(C_{\mathrm{new}})$
\ENDFOR

\RETURN $\hat{G}_R$

\end{algorithmic}
\end{algorithm}

\mypara{Reference Propagation}. During each workload execution, \sysname{} records graph-relevant runtime references at instrumented execution components, including arguments, return values, file accesses, objects, pointers, buffers, strings, and scalar parameters. It then correlates identical or derived references as they propagate across Java/Kotlin methods, JNI transitions, native functions, and resource accesses. These propagation paths produce dependency evidence \(D\) and can expose previously unseen execution components \(C_{\mathrm{obs}}\) that consume or produce graph-relevant references.

\mypara{Evidence-Based Graph Binding.}
Evidence-Based Graph Binding converts runtime observations and propagated references into an instantiated Recovery Graph $\hat{G}_R$. Rather than binding execution components based solely on framework APIs or function names, \sysname{} combines \textit{parameter evidence} with \textit{graph evidence} to determine which concrete execution components realize semantic graph nodes and dependencies.
\textbf{Parameter evidence.}
Runtime observations contain concrete parameter instances, whereas $G_R$ defines semantic parameter types. \sysname{} maps each observed runtime reference $p$ to a semantic type $\Gamma(p)=P$, such as a model artifact, tokenizer resource, model instance, execution context, token sequence, or generated token. An execution component becomes a candidate for semantic node $f$ when its observed inputs or outputs are consistent with the parameter types appearing in $In(f)$ or $Out(f)$. Because parameter types may occur at multiple stages and a semantic function may span several execution components, parameter evidence provides candidate associations rather than final bindings.
\textbf{Graph evidence.}
Parameter evidence alone is insufficient because graph-relevant references frequently propagate through wrappers, JNI transitions, converters, and other auxiliary components that do not themselves correspond to semantic graph nodes. \sysname{} therefore tracks the propagation of each concrete runtime reference across execution components and accepts a semantic dependency when the observed propagation path is consistent with the direction and parameter type of a dependency in $G_R$. The supporting runtime path may contain multiple intermediate components. Graph evidence therefore filters incidental parameter matches and progressively disambiguates candidate node bindings as additional dependencies are recovered.

The resulting $\hat{G}_R$ records the recovered execution components, deployment artifacts, runtime references, and dependency evidence required by the subsequent executable-reconstruction stage.

\mypara{Graph-Guided Expansion.} After graph binding, \sysname{} examines unresolved node interfaces and required dependencies in \(\hat{G}_R\). Runtime-discovered execution components whose observed inputs or outputs can satisfy these missing interfaces are promoted to new recovery candidates and instrumented in the next round. In this way, recovered dependencies serve not only as evidence of the current graph but also as guidance for exploring previously unseen portions of the inference pipeline.

\section{Implementation}\label{sec:implementation}
This section describes how \sysname realizes the runtime-independent reconstruction framework on Android applications. Following the design in Section~\ref{sec:design},
the implementation follows the three-stage architecture while emphasizing framework-independent recovery by separating platform-specific extraction from runtime-independent execution reconstruction. 

\mypara{Candidate Discovery Engine.}
We implement the Knowledge Base initially for four inference frameworks: llama.cpp, LiteRT-LM, ONNX Runtime GenAI, and MNN. Framework-specific identifiers are collected from public APIs, source code, model-loading logic, artifact formats, and configuration metadata. For each Android application, \sysname{} uses Apktool to enumerate packaged resources and manifests and JADX to recover Java/Kotlin code. A custom JNI parser resolves both exported JNI functions and mappings registered through \texttt{RegisterNatives}. For native libraries, LIEF enumerates ELF structures and available symbols, while LLVM demangling normalizes retained C++ symbol names; native candidates are represented using recovered symbols or module-relative offsets. \sysname{} additionally scans packaged assets, resources, and native-library sections for model, tokenizer, prompt, and configuration identifiers defined in the Knowledge Base. Each match is materialized as a per-app Candidate Index entry containing its framework, location, container, target, suggested semantic role, and capture specification. The resulting Candidate Index provides the concrete observation points used to generate the initial runtime instrumentation.

\mypara{Runtime Instrumentation.}
We implement runtime instrumentation using Frida~\cite{frida} on rooted Android devices. Each Candidate Index entry is translated into a hook according to its \texttt{location}, \texttt{target}, and \texttt{capture\_spec}. Java targets are resolved by class, method, and overload; JNI targets through exported symbols or recovered \texttt{RegisterNatives} mappings; and native targets by library and symbol or module-relative offset. File and metadata candidates are monitored through relevant filesystem, loader, and container-access functions. Rather than recording complete program state, \sysname{} captures only graph-relevant references specified by \texttt{capture\_spec}, including selected arguments and return values, Java/JNI objects, native pointers, file paths and descriptors, buffers, strings, and scalar parameters. The first recovery round instruments candidates obtained from static discovery, while subsequent rounds incrementally install hooks only for newly selected candidates.

\mypara{Reference Propagation.}
During each instrumented workload execution, \sysname{} records the graph-relevant references captured by installed hooks and normalizes them into common reference types, including file paths and descriptors, Java/JNI objects, native pointers, buffers, strings, and scalar values. \sysname{} then correlates explicit reference transfers across events to track how the same deployment object changes representation across execution layers. For example, a model artifact may propagate from a filesystem path to a file descriptor and mapped memory region, while a Java object may cross JNI and appear as a native pointer. These correlations are derived from observed producer--consumer operations rather than value equality alone. The resulting propagation records provide dependency evidence across Java/Kotlin, JNI, native code, filesystem accesses, and metadata operations, and also expose previously unseen execution components that interact with tracked references.

\mypara{Graph Binding and Guided Expansion.}
\sysname{} binds runtime observations to the Recovery Graph by combining the semantic types of captured references with their observed propagation paths. Each runtime reference is mapped to a graph-relevant parameter type using its \texttt{capture\_spec} and observation context, and an execution component becomes a candidate for a semantic node when its observed inputs or outputs are consistent with that node's interface. A binding is confirmed only when the corresponding producer--consumer propagation is also consistent with a dependency in $G_R$, allowing the supporting runtime path to traverse intermediate wrappers, JNI bridges, or auxiliary native functions. After each binding step, \sysname{} examines unresolved node interfaces and required dependencies in $\hat{G}_R$ and promotes runtime-discovered execution components that consume or produce compatible tracked references to new recovery candidates. Their \texttt{capture\_spec}s are generated automatically and only the newly selected targets are instrumented in the next round. Resolved bindings, previously instrumented targets, and rejected candidates are cached across rounds to avoid redundant expansion and instrumentation. Recovery terminates when neither the instantiated graph nor the candidate set changes, or when the configured round bound is reached.

\mypara{Deployment Reconstruction and Validation.}
The instantiated Recovery Graph, together with the recovered deployment artifacts and runtime parameters, provides the information needed to reproduce the local inference pipeline outside the original application. In our evaluation, we manually materialize this recovered specification using the corresponding inference runtime, assembling the recovered model and auxiliary artifacts and reproducing the observed tokenizer, prompt-template, configuration, and generation dependencies. We then execute the resulting deployment independently of the Android application and manually verify that it can successfully perform inference. Thus, \sysname{} automates recovery of the components and dependencies required for reconstruction, while final standalone materialization and validation are performed manually.

\section{Evaluation}\label{sec:eval}
We evaluate \sysname{} on the following research questions:
\textbf{RQ1:} Can \sysname recover on-device LLM deployments, and how effective?
\textbf{RQ2:} How does graph-guided recovery improve
recovery completeness and efficiency?
\textbf{RQ3:} Does the Recovery Graph generalize across heterogeneous inference frameworks?
\textbf{RQ4:} What security risks becomes possible after recovery?

\subsection{Experiment Setup}
\textbf{Dataset.}
Our dataset contains \textbf{38,412 Android applications} collected from Androzoo~\cite{allix2016androzoo}, dating from January 2024 to recent. The applications span productivity, education, entertainment, and etc. 
We also collected 20 applications from Github which we have the source code to verify the use of on-device LLMs. We consider these applications from Github as the ground truth for results validation.

\mypara{Execution Environment.}
Static analysis was performed on a Linux workstation equipped with 12 CPU cores and 32 GB of memory. Dynamic analysis was conducted using two rooted Google Pixel 6 running Android 13. 
We allow maximum 5 runtime executions for each application in candidate expansion and instrumentation.

We use a semi-automated workload, where model downloading, initiation, sending prompts can be automated, while human operators are needed for apps that includes complex navigation before the model downloading user interface. We consider a 600-second workload inactivity timeout to make sure LLMs have sufficient time to download, and two same-round process retries after early termination.

\subsection{RQ1: Recovery Effectiveness}

\subsubsection{Static Candidate Discovery}
Through static candidate discovery, 
\sysname identified on-device LLM evidences from \textbf{110} Android applications, covering the existence of \textbf{693} LLMs using various frameworks. 
Table~\ref{tab:knowledge_base} details the distribution of these applications and LLMs among frameworks, and how each category of knowledge base fields contribute to the discovered evidences.
We count the number of models through identified model download URLs, or in-app loading paths, and de-duplicate same models identified by both URL and in-app path. 
We count the number of applications through non-empty candidate index, including matched LLM artifact types, metadata, and functions.
The category of these applications and their popularity are detailed in Table~\ref{tab:app_categories} in the Appendix.
Because one application may use more than one LLMs or frameworks, the total number of applications or LLMs is smaller than summing up the number from each framework. 
Metadata, file extensions, and Java/JNI/Native functions are calculated based on the percentage of applications having matched evidences. 
We avoid calculating their raw numbers because repeated matched records can dominate the results.
From Table~\ref{tab:knowledge_base}, we found that LLama.cpp contains the most number of applications using on-device LLMs. Evidences span metadata, file extensions, and Java/JNI/Native functions. 
Other frameworks, such as ONNX GenAI, does not show file extension, because .onnx is intentionally excluded from the knowledge base to avoid false positive apps using small ONNX models. 

To validate the static discovery results, we manually tested every statically discovered applications and confirmed that only two applications are false positively reported. One application exported symbols from ONNX GenAI without using them, and the other used a small embedding model rather than a generative LLM (excluded from Table~\ref{tab:knowledge_base}). Due to the large amount of applications, we cannot verify the whole rest of 38k applications whether on-device LLMs are used or not. We sampled 100 applications and found no records of on-device LLMs through manually running each applications. On the 20 ground truth applications, \sysname's static analysis can find on-device LLM evidences from all of them.

Although candidate discovery can identify applications using on-device LLMs, these LLMs are not available to be validated or re-used until runtime execution. Runtime execution may also find more LLMs because applications may have used string obfuscation to hide identifiable traces from being discovered by static analysis.

\begin{table}[!t]
\caption{\sysname's static candidate discovery identified 110 unique Android applications using on-device LLMs.}
\label{tab:knowledge_base}
\resizebox{\columnwidth}{!}{%
\begin{tabular}{lrrrrr}
\toprule
\multicolumn{1}{c}{\textbf{Framework}} &
  \multicolumn{1}{c}{\textbf{Apps}} &
  \multicolumn{1}{c}{\textbf{Models}} &
  \multicolumn{1}{c}{\textbf{Metadata}} &
  \multicolumn{1}{c}{\begin{tabular}[c]{@{}c@{}}\textbf{File}\\\textbf{Extension}\end{tabular}} &
  \multicolumn{1}{c}{\begin{tabular}[c]{@{}c@{}}\textbf{Java/JNI/}\\\textbf{Native}\end{tabular}} \\
\midrule
Llama.cpp  & 89 & 614 & 66.29\% & 66.29\% &  96.63\% \\
LiteRT LM  & 30 & 64  & 60.00\% &  60.00\% &  96.67\% \\
ONNX GenAI & 4  & 0   & 0.00\%   &  0.00\%  &  100.00\% \\
MNN        & 8  & 15  & 12.50\%  &  87.50\%  &  37.50\% \\
\midrule
\textit{Total (unique) } & 110 & 693 & 66.36\% & 67.27\% &  95.45\% \\
\bottomrule
\end{tabular}}
\end{table}

\subsubsection{Dynamic LLM Artifact Recovery}
Through dynamic analysis, \sysname recovered 1403 distinct on-device LLMs after deduplication, substantially expanding the set observable through static analysis alone.
This difference indicate that many applications acquire or materialize model artifacts only during execution, for example through dynamically resolved storage paths. 
Representative model distributions are reported in Table~\ref{tab:llm_model_popularity} in the Appendix. Although our evaluation focuses on LLM reconstruction, the recovered corpus also contains vision-language models (VLMs), indicating that multimodal models are increasingly deployed through similar mobile inference infrastructures.

Dynamic recovery requires successfully exercising the application's inference workflow. In practice, this is not always possible. Some applications require account login, paid subscriptions, model downloads, or multi-step tutorial and configuration flows before inference can be triggered. Others employ anti-instrumentation mechanisms that detect Frida and terminate or crash during execution. We exclude applications for which the target inference workload cannot be successfully exercised under instrumentation and discuss these limitations in Section~\ref{sec:discussion}. 

\mypara{Recovered deployment artifacts.} 
For the applications that remain instrumentable, \sysname{} recovers model files with auxiliary artifacts required by the local inference pipeline, including tokenizers, prompt templates, model/generation configurations, and runtime libraries.
Table~\ref{tab:recovery_results} demonstrates the results among the four frameworks.
The table contains 1,066 models from these frameworks; the larger total of 1,403 additionally includes models collected through runtime navigation without instrumentation.

The number of auxiliary artifacts is smaller than the number of models because these artifacts are frequently shared across models or packaged within framework-specific model containers. For llama.cpp, GGUF files can embed tokenizer vocabularies, special tokens, chat templates, and model metadata, so a separate tokenizer or prompt-template file is not required for every recovered model. LiteRT-LM exhibits a similar pattern because its \texttt{.litertlm} deployment format can package multiple inference dependencies together. Consequently, the relatively small number of separately recovered tokenizer, template, and configuration files does not imply that these dependencies are absent. 
ONNX GenAI and MNN deployments use heterogeneous artifact layouts, with tokenizers, prompt templates, configurations, and weights distributed across external files or application logic. because relatively few ONNX GenAI and MNN applications remain after workload and instrumentation filtering, we treat their artifact distributions as indicative rather than conclusive.


We distinguish ONNX Runtime GenAI from the broader ONNX Runtime ecosystem. ONNX Runtime supports both conventional DNNs and language models, whereas ONNX Runtime GenAI provides generation-specific functionality for generative models. Our reconstruction results in Table~\ref{tab:recovery_results} include only deployments identified as ONNX Runtime GenAI.

\mypara{Deployment patterns and proprietary models.}
Not all recovered models should be interpreted as proprietary application assets. We observe three recurring deployment patterns. First, applications expose a large collection of publicly available models (e.g. > 10) and allow users to select among them. Second, applications provide one or more example models but are primarily designed for users to import their own models. Third, applications ship only a small number of application-specific models (e.g. 1 to 3) tailored to a particular task, application, or hardware profile. These applications are also more likely to employ access restrictions or software-protection mechanisms, such as paid subscriptions, Pairip, or anti-Frida checks.
We classify 30\% of the analyzed applications into this third category, representing most likely deployments to contain proprietary or application-specific model assets.

Despite these software-level protections, we did not observe protection mechanisms specifically designed to protect the semantics or execution dependencies of on-device LLM inference. Existing protections primarily restrict application access, impede instrumentation, or obscure packaged artifacts rather than protecting the complete inference deployment once its components are materialized in userspace. We discuss these protection patterns and their limitations further in Section~\ref{sec:discussion}.

\begin{table}[!t]
\caption{\sysname's recovery results from dynamic analysis.}
\label{tab:recovery_results}
\resizebox{\columnwidth}{!}{%
\begin{tabular}{lrrrrr}
\toprule
\multicolumn{1}{c}{\textbf{Framework}} &
  \multicolumn{1}{c}{\textbf{Models}} &
  \multicolumn{1}{c}{\textbf{Tokenizer}} &
  \multicolumn{1}{c}{\begin{tabular}[c]{@{}c@{}}\textbf{Prompt}\\\textbf{Template}\end{tabular}} &
  \multicolumn{1}{c}{\textbf{Config}} &
  \multicolumn{1}{c}{\begin{tabular}[c]{@{}c@{}}\textbf{Runtime}\\\textbf{Lib}\end{tabular}} \\
\midrule
Llama.cpp  & 869  & 54 & 51 & 51 & 78 \\
LiteRT LM  & 132 & 19 & 19 & 19 & 28 \\
ONNX GenAI & 9    & 2  & 1  & 1  & 4  \\
MNN        & 55  & 2  & 1  & 3  & 3  \\
\midrule
\textit{Total  } & 1066 & 77 & 72 & 74 & 113  \\
\bottomrule
\end{tabular}}
\end{table}

\subsection{RQ2: Dependency-Guided Recovery}
We evaluate the contribution of dependency propagation and graph-guided expansion to the completeness and efficiency of \sysname{}. We compare three modes: (i) \texttt{no dynamic propagation}, which performs runtime correlation and graph binding but disables dependency propagation; (ii) \texttt{no graph guided expansion}, which retains runtime discovery and dependency propagation but restricts instrumentation to runtime-discovered candidates without Recovery Graph-guided expansion; and (iii) Full \sysname{}, which performs iterative correlation, dependency propagation, graph binding, and graph-guided candidate expansion.

We measure both recovery completeness and instrumentation cost. \textit{Candidates} is the number of distinct file, function, or metadata matches from the knowledge base that were observed during workload execution; \textit{Hooks} is the number of distinct instrumentation hooks successfully installed; and \textit{Events} is the number of runtime trace events collected, excluding instrumentation-control events. To measure completeness, we construct a framework-specific recovery oracle that specifies the semantic components and dependencies required to reconstruct an executable deployment. \textit{Artifact Completeness} measures the fraction of required artifact roles recovered for each deployment. \textit{Dependency Completeness} measures the fraction of oracle dependencies for which \sysname{} recovers both endpoints and a valid dependency relation. \textit{Recovery Completeness} jointly measures recovery of required semantic components and their dependencies. We report the average of each metric across evaluated deployments.

\begin{table}[!t]
\caption{Graph-guided runtime analysis improves recovery and dependency completeness while controlling instrumentation overhead.}
\label{tab:ablation}
\resizebox{\columnwidth}{!}{%
\begin{tabular}{lrrrrrr}
\toprule
\multicolumn{1}{c}{\textbf{Mode}} &
\multicolumn{1}{c}{\textbf{Candi.}} &
\multicolumn{1}{c}{\textbf{Hooks}} &
\multicolumn{1}{c}{\textbf{Events}} &
\multicolumn{1}{c}{\begin{tabular}[c]{@{}c@{}}\textbf{Art.}\\\textbf{Comp.}\end{tabular}} &
\multicolumn{1}{c}{\begin{tabular}[c]{@{}c@{}}\textbf{Dep.}\\\textbf{Comp.}\end{tabular}} &
\multicolumn{1}{c}{\begin{tabular}[c]{@{}c@{}}\textbf{Rec.}\\\textbf{Comp.}\end{tabular}} \\
\midrule
No Prop.
  & 6.83 & 15.94 & 4,430 & 100\% & 8.93\% & 46.03\% \\

\multicolumn{1}{c}{\begin{tabular}[c]{@{}c@{}}
No Graph Exp.
\end{tabular}}
  & 1.94 & 3.83 & 2,427 & 100\% & 11.54\% & 35.04\% \\

Full \sysname
  & 9.26 & 16.47 & 1,599 & 100\% & 51.79\% & 65.08\% \\
\bottomrule
\end{tabular}}
\end{table}

Table~\ref{tab:ablation} shows that dependency propagation and graph-guided expansion are complementary. All three modes achieve 100\% artifact completeness, indicating that locating model artifacts alone is comparatively straightforward and does not distinguish whether their execution dependencies can be reconstructed. In contrast, disabling dynamic propagation reduces dependency completeness from 51.79\% to 8.93\% and recovery completeness from 65.08\% to 46.03\%. Without propagation, \sysname{} can still observe and bind individual candidates, but cannot follow runtime references to establish the producer-consumer relationships needed to connect them.

Disabling graph-guided expansion has a different effect. The number of observed candidates decreases from 9.26 to 1.94 and installed hooks from 16.47 to 3.83, because recovery is limited to candidates directly exposed by runtime discovery. Consequently, dependency completeness falls to 11.54\% and overall recovery completeness to 35.04\%. This result shows that runtime discovery alone exposes only a small portion of the inference pipeline and that the Recovery Graph is necessary to identify additional candidates that become relevant as dependencies are recovered.

Finally, Full \sysname{} achieves the highest dependency (51.79\%) and recovery completeness (65.08\%) while collecting only 1,599 events, compared with 4,430 without propagation and 2,427 without graph-guided expansion. Although Full \sysname{} installs more hooks and observes more candidates, graph-guided instrumentation focuses tracing on dependencies relevant to reconstruction and avoids repeatedly collecting low-value events. Overall, the ablation demonstrates that artifact discovery alone is insufficient: \textit{dependency propagation establishes how runtime components are connected, while graph-guided expansion determines where instrumentation should proceed next to recover a more complete executable deployment.}

\subsection{RQ3: Generality of the Recovery Graph}
To evaluate whether the Recovery Graph captures framework-independent LLM execution semantics, we evaluate it against three additional frameworks, ExecuTorch, MediaPipe LLM Inference, and MLC, which were not used to construct the Recovery Graph. We identify applications and deployed models using each framework and independently construct their oracle execution pipelines from framework implementations, application code, and runtime observations. We then map each oracle pipeline to the semantic nodes and dependency relations defined by the Recovery Graph.

Table~\ref{tab:graph-generality} shows that the Recovery Graph generalizes well to all three held-out frameworks.
Node Fit is the fraction of oracle semantic nodes representable by existing Recovery Graph node types. Dependency Fit is the fraction of oracle dependencies representable by existing Recovery Graph dependency types. Pipeline Fit indicates whether the existing graph can represent a connected end-to-end execution pipeline across the required LLM execution stages without introducing a new semantic node or dependency category. ExecuTorch and MLC achieve complete node and dependency fit: all five oracle semantic nodes and all four required dependencies can be represented without extending the graph. MediaPipe achieves 4/5 node fit and 3/4 dependency fit. The unmatched node and dependency correspond to the lack of an explicit OutputDecoding mapping, which also leaves AutoregressiveGeneration → OutputDecoding unsupported.
However, the oracle can treat generateResponse as a fused generation-and-output operation and thereby produce a connected end-to-end execution pipeline for MediaPipe.

\begin{table}[!t]
\caption{Generality of the Recovery Graph on three held-out LLM frameworks not used during graph construction.}
\label{tab:graph-generality}
\centering
\resizebox{\columnwidth}{!}{
\begin{tabular}{lrrrrc}
\toprule
\textbf{Framework} &
\textbf{Apps} &
\textbf{Models} &
\textbf{Node Fit} &
\textbf{Dep. Fit} &
\textbf{Pipeline Fit} \\
\midrule
ExecuTorch
& 1 & 19 & 5/5 & 4/4 & \checkmark \\

MediaPipe LLM
& 9 & 18 & 4/5 & 3/4 & \checkmark \\

MLC
& 3 & 19 & 5/5 & 4/4 & \checkmark \\
\bottomrule
\end{tabular}}
\end{table}

Overall, these results suggest that the Recovery Graph captures semantic structure shared across heterogeneous LLM runtimes rather than encoding framework-specific implementations. All three frameworks can be represented as complete inference pipelines, while only MediaPipe introduces framework-specific internal structure not directly captured by the abstraction.


\subsection{RQ4: Security Implications}

We conducted a comparative case study on one reconstructed deployment from three frameworks to examine what security-relevant controls become exposed once an on-device LLM can execute independently of its host application. For each deployment, we evaluate three forms of exposure. First, \textbf{instruction exposure} measures whether system prompts, task-specific instructions, and refusal- or safety-related policies can be recovered. As shown in Table~\ref{tab:system_prompts}, system prompts were recovered from all three representative deployments. Second, where such safeguards were present, we evaluated \textbf{safeguard modification} by removing the recovered application-layer instruction and comparing the reconstructed deployment before and after removal using refusal metric. Third, we examined \textbf{inference-control exposure}, including tokenizer or preprocessing dependencies and generation parameters that had previously been fixed or hidden by the host application. Together, these experiments evaluate not merely whether \sysname{} recovers the dependencies required for inference, but whether executable reconstruction also exposes deployment-level controls that can subsequently be inspected or modified.

The three deployments reveal different levels of exposure. Application A,  which uses the llama.cpp framework, exposed its system prompt and refusal-related instructions. Removing the recovered refusal instruction reduced the refusal rate to 56.7\% over 30 prompts compared to the default refusal setting, indicating that refusal behavior depends on the application-layer instruction rather than being enforced entirely by the underlying model. Application B, based on ONNX Runtime GenAI, exposed both system-prompt information and tokenizer-related artifacts, allowing exposure of not only behavioral instructions but also preprocessing dependencies necessary to reproduce the model's original inference pipeline. Application C, based on LiteRT-LM, exposed the broadest control surface, including its system prompt, refusal-related instructions, and generation configuration; reconstruction therefore allowed parameters such as temperature, top-$k$, and max tokens, as well as other recovered parameters, to be modified independently. Modifying the recovered temperature parameter from 0.7 to 1 changed the generated response for 25 of 30 prompts (83.3\%), while the reconstructed deployment remained executable. These cases show that executable reconstruction exposes not only the artifacts and dependencies needed to reproduce inference, but also deployment-level instructions and controls that may normally be enforced by the surrounding application. Once reconstructed, such controls can become directly inspectable and, where they are represented outside the underlying model, modifiable outside the application’s intended execution boundary.

\begin{table}[!h]
\centering
\scriptsize
\setlength{\tabcolsep}{3pt}
\caption{Representative system prompts recovered from reconstructed deployments.}
\label{tab:system_prompts}
\begin{tabular}{p{0.10\linewidth} p{0.82\linewidth}}
\toprule
\textbf{App} & \textbf{System Prompt} \\
\midrule
App A & ``You are Local LLM/AI, a helpful, intelligent offline AI running locally on this mobile device. Keep your responses concise and precise.'' \\
App B & ``Your answers should not include any negative prompt.'' \\
App C & ``You are a helpful AI assistant.'' \\
\bottomrule
\end{tabular}
\end{table}

\section{Related Work}
\label{sec:relatedwork}

\textbf{Model Extraction in Mobile Apps.} 
Prior work has explored techniques for extracting machine learning models from Android applications through both static and dynamic analysis. Early efforts such as DL Sniffer~\cite{xu2019first} statically analyze decomposed APKs to identify embedded model files, but are limited when models are encrypted or stored in unconventional formats. ModelXRay~\cite{sun2021mind} extends this approach by combining static and dynamic analysis to detect on-device ML usage and recover models even under obfuscation. AdvDroid~\cite{deng2022understanding} further improves extraction by hooking into model loading routines and dumping decrypted weights from runtime memory. DeMistify~\cite{demistify2024} automates large-scale extraction and code recovery, demonstrating that model extraction is feasible at scale across thousands of real-world apps.  
Beyond ML-specific tools, general Android program analysis frameworks such as FlowDroid ~\cite{arzt2014flowdroid} and TaintDroid ~\cite{enck2014taintdroid} provide complementary capabilities for analyzing data flows and runtime behaviors, while dynamic instrumentation frameworks (e.g., Frida~\cite{frida}) enable fine-grained inspection of native libraries. Our work differs from prior mobile model extraction by targeting \textit{executable LLM deployments rather than individual model files}. Modern on-device LLM inference depends on distributed artifacts and runtime state, including tokenizers, prompt templates, generation configurations, dynamically materialized models, and framework-specific producer--consumer dependencies. \sysname{} therefore reconstructs these dependencies across heterogeneous runtimes rather than treating model recovery as file identification or memory dumping.

\textbf{Model Protection and Secure Inference.} 
To mitigate such threats, prior work has proposed various protection mechanisms, including model watermarking and fingerprinting~\cite{adi2018turning,lukas2021deep}, secure model serving, and encrypted model storage. In the context of trusted execution environments (TEEs), systems such as Slalom~\cite{tramer2019slalom} and related secure inference frameworks leverage hardware-assisted isolation to protect model confidentiality during execution. Additionally, split inference and partitioned DNN execution~\cite{teerapittayanon2017distributed,matsubara2019distilled} reduce exposure by distributing computation across trusted and untrusted components. 
In contrast to these works, which focus on either remote extraction or protected inference, our study provides an empirical analysis of \textit{real-world exposure risks in deployed mobile LLM applications}, highlighting the gap between existing protection techniques and current deployment practices.

\textbf{Post-Extraction Security Risks.}
Prior work shows that increased model access can enable diverse post-extraction attacks. BadEdit~\cite{li2024badedit} demonstrates that lightweight model editing can implant attacker-controlled backdoors by directly modifying model behavior. In contrast, BadChain~\cite{xiang2024badchain} introduces an inference-time backdoor that manipulates chain-of-thought reasoning through poisoned demonstrations and trigger patterns without modifying model parameters. These studies illustrate two complementary risks enabled or amplified by unrestricted model access: direct modification of the recovered model and unconstrained adversarial manipulation of its inference behavior.

Related empirical studies of mobile AI primarily characterize deployment frameworks and protection practices for conventional ML/DL models~\cite{li2025empirical}, while LLM security research generally assumes that the target model is already accessible through a checkpoint, API, or experimental environment. Neither addresses the preceding systems-security problem studied here: \textit{recovering an independently executable LLM deployment from a real-world mobile application}. \sysname{} bridges this gap by reconstructing the artifacts and runtime dependencies required for standalone inference, thereby enabling downstream security analysis outside the application's intended execution environment.

\section{Discussion}
\label{sec:discussion}

\mypara{LLM data protection is much weaker than code-level protection.}
\sysname found that applications apply substantial code-level protection.
For example, we found 107 apps containing DEX/R8 obfuscation, including using short identifiers for classes and methods as a heuristic, 19 apps having no classes under the package namespace.
We found that all apps using native code have retained dynamic function symbols necessary for linking, while 118 apps fully strip ordinary ELF symbol tables.
Approximately 67\% of dynamic function names were C++-mangled, and reflection-related APIs appeared throughout the corpus.
In addition, we found 81 apps contain Pairip licensing blocks to prevent attackers performing dynamic analysis.


On the other hand, LLM data protection is much weaker.
All inspected tokenizers are readable and valid, without protection. These include \texttt{tokenizer.json} exposing normalizer, pre-tokenizer, post-processor, decoder, vocabulary model, special tokens, truncation, and padding, 
\texttt{tokenizer\_config.json} exposing BERT tokens such as [CLS], [MASK], [SEP], [UNK], case normalization and maximum sequence length, and 
\texttt{token\_display\_mapping.json} directly mapping token IDs to display text. 
Even when applications use tokenizer binaries, sentencepiece.model plus .tiktoken tables, 
standard tooling can recover their vocabulary and normalization rules.
The inspected prompt templates are exposed in plaintext as well.
At least 14 applications have their system prompt and behavioral instructions exposed without executing the applications.
For example, one application includes a 221KB valid JSON file exposing various named prompts, such as character/persona construction, conversation analysis, memory extraction and deduplication, planning and reasoning, and
coaching and speaking behavior.
Another application bundles larger prompt-library TSV files for 14 languages, including completely exposed multilingual prompt logic.
We also found one application bundling 20 prompt-oriented \texttt{SKILL.md} covering administration, app building, automation, business, payments, and so on, which are ordinary Markdown without any protection.


Code-level protection is insufficient in preventing on-device LLM extraction.
\sysname has shown that DEX/R8 obfuscation and other code-level protection can only protect Java/Kotlin program structure, but does not apply to plaintext model artifacts, such as tokenizer or prompt assets. 
Download proxies can hide the upstream URL or token handling, but LLM artifacts are still downloadable without extra authorization.
Moreover, Pairip blocks unauthorized runtime execution while still leaves static evidence of model URLs, tokenizers, and prompts. Static analysis can reveal these artifacts even when the application refuses to run.

\mypara{Customized LLM library as an indirect protection.}
\sysname found customized LLM libraries to support hardware variance and optimization, while these customization provides indirect protection to the LLM execution pipeline. 
Specifically, we identified 8 customized families from 26 applications using LLama.cpp, of which 16 apps use the same React Native wrapper family to support CPU/GPU variants.
They all retain LLama.cpp concepts in GGUF loading, tokenization, decoding, and sampling. However, due to the differences in exported APIs, JNI namespaces, and renamed internals, \sysname may fail with missing candidate index. Executing these model artifacts using a standard LLama.cpp library may cause behavior differences. 
Similarly for MNN, we found 2 custom wrapper families both retaining standard \texttt{libMNN.so}, while implementing application-specific preprocessing, model orchestration, or JNI interfaces. These customized LLM libraries may still expose to \sysname, but can cause reduced fidelity in the extracted model artifacts.

\mypara{Indirect but effective on-device LLM protection.}
\sysname has seen challenges in automating the dynamic extraction for on-device LLMs. For example, we found 21 apps requiring subscription/trial/upgrade gates, 64 apps containing onboarding flows, 74 apps using cross-platform/custom-rendered UI, 23 apps using non-intuitive user interface ($>$ 240 packaged layouts or $>$ 30 declared activities), and 6 apps explicitly require login, registration, or phone verification (excluding third-party login, such as Google).

The above design may not intentionally aim to protect the on-device LLMs, but frustrates automated extraction attacks such as \sysname. 
\sysname will fail to extract LLM artifacts if their host app does not contain statically identifiable model path/URL, while their runtime execution is prohibited by the navigation difficulties. 
However, advanced persistent attackers can bypass the app navigation difficulties and extract the LLM models and their execution pipeline.

\mypara{On-device agent extraction.}
During the dynamic analysis, \sysname extracted 5 Android applications running on-device agents that provide functionality such as calendar summarization and event booking, web automation and messaging, PDF analysis and so on. Each application declares 6 to 80 native tools, and 9 to 30 bundled skills. 
Different from on-device LLMs, the most valuable targets within on-device agents should include the agent's \textit{declarative and behavioral state}, including agent records (e.g., allowed skills, channel mappings, and delegation relations), skill manifests (e.g., , tool list, parameter schema, declared network/files/memory/credential access), tool schema (e.g., function names, owner-only/risky-action annotations), prompt assembly (e.g. system prompt + skill prompts + retrieved memory + conversation + tool descriptions), and execution traces (e.g., model request, tool call, authorization decision, result/exception).

\sysname can recover their underlying LLMs and their execution dependencies using the dependency-guided extraction. However, an agent's executable behavior extends beyond the currently defined recovery graph. The LLM acts as a decision-making component that interprets user requests and determines when and how to invoke external capabilities, while the actual actions are implemented through app-side tools, APIs, and system interfaces. For example, a calendar agent may translate a natural-language request into structured parameters and subsequently invoke Android calendar APIs to query or create events. 
Our analysis shows that these additional components leave observable runtime dependencies and create a natural extension of \sysname's graph abstraction, where tool interfaces and their dispatch functions can be represented as downstream nodes connected to the recovery graph.

On-device agents also expand the security implications of extraction. 
For agents, the recovered execution path can reveal the agent's tool vocabulary, tool-selection logic, parameter construction, and application-side enforcement points. An attacker who reconstructs these dependencies can learn not only \emph{what the model generates}, but also \emph{how model outputs are translated into privileged actions}. 
This means that protecting model artifacts alone is insufficient as mobile applications increasingly adopt agentic functionality.

\section{Conclusion} \label{sec:conclusion}
This paper presented \sysname{}, a generalized framework for reconstructing executable on-device LLM deployments from Android applications. Rather than treating model extraction as recovery of individual weight files, \sysname{} models an LLM deployment as a set of artifacts, execution components, and runtime dependencies that collectively realize inference. Its On-device LLM Recovery Graph provides a framework-independent abstraction of these components, while dependency-guided recovery combines static evidence with runtime instrumentation to progressively reconstruct their relationships across heterogeneous inference frameworks. Our large-scale study demonstrates that on-device LLM artifacts are widely exposed through both packaged and dynamically materialized deployments, and that the Recovery Graph captures the execution semantics of additional frameworks not used in its design. More importantly, reconstructing the complete inference deployment enables models to execute independently of their original applications, exposing them to downstream attacks such as safety removal and fine-tuned backdoor. 




\section*{Ethical Considerations}

\textbf{Stakeholders.} Our research may impact stakeholders including app vendors, model vendors (sometimes the same as the app vendor), security researchers, and mobile app users. 
\textbf{(i) Ethical principles:} since on-device LLM is trending, this research aims to understand the potential security impact in deploying local LLMs on devices. The research outcome should encourage model and app vendors to create more secure and less biased LLMs to benefit the large population of mobile app users.
\textbf{(ii) Harms:} app vendors and model vendors may encounter financial loss and reduced business competitiveness if their LLM models (i.e., the core intellectual property of the app) are being stolen. Malicious vendors may clone their app and LLM inference pipeline at a lower cost. 



\textbf{Mitigation.} To minimize the potential harm to app and model vendors, we have anonymized all app names in this paper. Moreover, we have disclosed the potential harms to vendors whose models have been extracted three months before this paper submission. We have received responses from four vendors. 
Specifically, one of them respond saying that they realized the issue while they are still working to figure out a solution. They are interested in continuous discussion with us.
Two vendors expressed no concerns because they mostly use open source models, or user chosen models. Two vendors are interested in learning about the extraction process and
are pursuing collaboration to improve model security. 
We offered to provide technical documentation and proof-of-concept steps to demonstrate the extraction vulnerability. 
To further reduce the chance of potential harms, we will not publicly disclose the complete runtime-assisted recovery pipeline 
(more details in Section Open Science) to automatically recover proprietary on-device LLM from devices. However, by providing evidences that such attacks can happen through publishing this paper, we envision to gain broader awareness of on-device LLM security.

\textbf{Decision.} Following the "Beneficence" principle, our research aims at \textit{(i) maximizing potential benefits} to the large population of mobile users who rely on LLMs for daily tasks by providing more secure and less biased LLM solutions, 
while \textit{(ii) minimizing possible harms} to app and model vendors by working closely with them in improving LLM security. We decide to proceed with the research and the decision to publish the research.

\section*{Open Science}


To support transparency and reproducibility, we release the code for static candidate discovery, including the framework knowledge bases, dynamic dependency guided propagation and expansion,  and supporting scripts for automation and evaluation. 
However, we exclude the program that automatically copies identified LLM artifacts and dependencies from the phone to a server. This prevents potential misuse of the project to extract LLM artifacts in scale, to protect the core intellectual property to application and model vendors. 
The 38k application collection comes from Androzoo which can be accessed publicly with a requested key. We are not sharing this due to the public availability and large size. We will save the identified applications using on-device LLMs in a private drive, and allow reviewers and other researchers to access and evaluate. 
Our open pipeline, analysis scripts, and validated results are available at: \url{https://anonymous.4open.science/r/LLMXRay-4EA8/}.

\bibliographystyle{plainurl}
\bibliography{references}

\appendix

\section*{Appendix}

\subsection{Application and Model Distributions}
Table~\ref{tab:app_categories} summarizes the categories of applications in which \sysname{} identifies on-device LLM usage. Productivity and tool applications account for the largest groups, with 60 and 29 applications, respectively, while on-device LLMs also appear in photography, communication, education, entertainment, health and fitness, sports, and lifestyle applications. Several categories include applications with tens of millions to billions of cumulative downloads, indicating that on-device LLM deployment is not limited to experimental or low-adoption applications.

\begin{table}[!h]
\centering
\footnotesize
\caption{Distribution of applications using on-device LLMs. }
\label{tab:app_categories}
\begin{tabular}{lll}
\toprule
\textbf{Category} & \textbf{App Count} & \textbf{Total Downloads} \\
\midrule
PRODUCTIVITY & 60 & 2.7M \\
TOOLS & 29 & 1.3M \\
PHOTOGRAPHY & 9 & 61.0M \\
COMMUNICATION & 6 & 21.0B \\
EDUCATION & 6 & 10.0M \\
ENTERTAINMENT & 4 & 10.0M \\
HEALTH\_AND\_FITNESS & 3 & 10.6M \\
LIFESTYLE & 3 & 700 \\
SPORTS & 2 & 10.0M \\
Others\textsuperscript{†} & 50 & -- \\
\bottomrule
\end{tabular}
\\\small\textsuperscript{†}\textit{Others} means the category is not specifically labeled. 
\end{table}

Table~\ref{tab:llm_model_popularity} reports representative model families recovered by \sysname{}. The deployments span a broad range of model sizes, parameter counts, modalities, and quantization formats. Frequently observed families include LLaMA, Phi, Gemma, Qwen, Mistral/OpenHermes, and DeepSeek, with individual applications often supporting multiple model variants. Most recovered models are text-only LLMs, but we also observe code models, speech-related models, and several vision-language models, including Qwen2.5-VL, Phi3-Vision, and LFM2-VL. Quantization is common among widely deployed families, particularly 4-bit variants, reflecting the memory and computational constraints of mobile execution. Together, these results illustrate substantial heterogeneity in real-world on-device model deployments and motivate a reconstruction approach that does not depend on a particular model family, size, modality, or quantization scheme.

\begin{table*}[!h]
\centering
\caption{Representative on-device LLMs extracted by \sysname (grouped by model family and sorted by popularity). \sysname also extracted vision language models from Android applications.}
\label{tab:llm_model_popularity}
\resizebox{0.85\textwidth}{!}{%
\begin{tabular}{lrrrrll}
\toprule
\textbf{Model Family} & 
\textbf{Apps} & 
\textbf{Variants} & 
\textbf{Size (GB)} & 
\textbf{Params (B)} & 
\textbf{Modality} & 
\textbf{Quantization Support} \\
\midrule
LLaMA                         & 26  & 5   & 0.69 – 8.0     & 1B – 8B    & Text           & Q4\_K, Q5\_0, Q8\_0 and others \\
Phi                           & 21  & 5   & 1.62 – 3.94    & 2B – 4B    & Text           & Q2\_K, Q4\_0, Q5\_0 \\
Gemma                         & 25  & 6   & 0.56 – 5.76    & 1B – 9B    & Text           & Q4\_K, Q4\_K\_M, Q5\_K\_M \\
Qwen                          & 23  & 4   & 0.28 – 4.7     & 0.5B – 7B  & Text           & Q4\_K, Q6\_K \\
Mistral (+OpenHermes)         & 10   & 3   & 2.0 – 7.9      & 3B – 13B   & Text           & Q4\_K, Q8\_0 \\
DeepSeek (incl. Distill)      & 11   & 3   & 1.12 – 4.92    & 1.5B – 8B  & Text           & Q4\_K\_M, Q5\_K\_M \\
TinyLLaMA                     & 7  & 1   & 0.59 – 1.1     & 1.1B       & Text           & Q4\_K \\
SmolLM2                       & 8   & 1   & 1.4 – 1.82     & 1.7B       & Text           & Q4\_K\_M \\
Stable Diffusion v1.5         & 2   & 1   & 1.9            & --         & Vision         & Not applicable \\
Qwen2.5-VL                    & 2   & 1   & 6.6            & --         & Vision-Language& Not observed \\
StableLM 2 Chat               & 2   & 1   & 0.97 – 0.98    & 1.6B       & Text           & Not observed \\
MiniCPM                       & 2   & 1   & 2.6            & 4B         & Text           & Not observed \\
Gemmasutra Mini               & 2   & 1   & 2.15           & 2B         & Text           & Not observed \\
OpenELM                       & 1   & 3   & 0.29 – 1.15    & 270M – 1.1B& Text           & Not observed \\
MobileLLM                     & 1   & 2   & 0.05 – 0.65    & 125M – 1B  & Text           & Not observed \\
GPT-2                         & 2   & 2   & 0.17           & 124M       & Text           & Not observed \\
ChatGLM3                      & 1   & 1   & 3.89           & 6B         & Text (Chinese) & Not observed \\
WizardLM                      & 1   & 1   & 7.9            & 13B        & Text (Instruct)& Q8\_0 \\
Phi3-Vision                   & 1   & 1   & 2.87           & --         & Vision-Language& Not observed \\
Rocket                        & 2   & 2   & 2.9-3.0            & 3B         & Text           & Q8\_0 \\
NeuralBeagle14                & 1   & 1   & 4.1            & 7B         & Text           & Not observed \\
Silicon-Maid                 & 1   & 1   & 4.4            & 7B         & Text           & Not observed \\
NeuralDaredevil Abliterated   & 1   & 1   & 4.9            & 8B         & Text           & Not observed \\
Hermes 3                      & 1   & 1   & 1.69           & 3B         & Text           & Not observed \\
Ministral                     & 1   & 1   & 2.0            & 3B         & Text           & Not observed \\
Sailor2-1B-Chat               & 1   & 1   & 1.0            & 1B         & Text           & Not observed \\
internlm-chat-7b              & 1   & 1   & 4.2            & 7B         & Text           & Not observed \\
Puma LLM                      & 1   & 1   & 0.81           & 1B         & Text           & Not observed \\
Baichuan2-7B-Chat             & 1   & 1   & 4.1            & 7B         & Text           & Not observed \\
Yi-6B-Chat                    & 2   & 1   & 3.1 - 3.42            & 6B         & Text           & Not observed \\
GLM-4-9B-Chat                 & 1   & 1   & 5.2            & 9B         & Text           & Not observed \\
reader-lm-0.5b               & 1   & 1   & 0.55 – 1.34     & 0.5B–1.5B  & Text           & Not observed \\
fuyu-8b                       & 1   & 1   & 5.96           & 8B         & Vision-Language& Not observed \\
phonelm-1.5                  & 1   & 1   & 2.5            & 1.5B       & Speech/ASR     & Not observed \\
StableCode-3B                 & 1   & 1   & 1.5            & 3B         & Code           & Not observed \\
H2O Danube                    & 1   & 3   & 1.06 – 2.39    & 1.8B – 4B  & Text           & Not observed \\
gemma-3n                    &  6  & 2   & 3.2 – 4.6    & 2B - 8B  & Vision-Language           & Q4\_0, Q4\_K\_M, Q6\_K, Q8\_0 and others \\
Tesslate Tessa T1                    & 2   & 1   & 1.06 -5.75    & 3B  & Text           & Q3\_K, Q3\_K\_L, Q3\_K\_M, Q3\_K\_S, Q4\_0 and others \\
LFM2-VL                    & 2   & 1   & 0 – 0    & 
1.6B & Vision-Language           & F16, Q4\_0, Q8\_0 \\
SmolVLM2--Instruct                     & 2   & 1   & 0.44 - 1.80    & 500M  & Vision-Language           & Q8\_0 \\
Chocolatine                    & 1   & 1   & 2.62    & 3B  & Text           & Q4 \\
MiniCPM-V-4                    & 1  & 1   & 2.9    & - & Vision-Language           & Q4\_0, Q4\_K\_M, Q5\_K\_M, Q8\_0 and more \\
Jan-v1-4B                    & 1   & 1   & 3.99    & 4B  & Text           & Not observed \\
NuExtract-v1.5                    & 1   & 1   & 2.23    & -  & Text           & Not observed \\
EXAONE-3.5-2.4B-Instruct                   & 1   & 1   & 1.53    & 2.4B  & Text           & Not observed \\
Hunyuan-1.8B-Instruct                   & 1   & 1   & 1.06    & 1.8B  & Text           & Not observed \\
\bottomrule
\end{tabular}
}

\end{table*}

\subsection{Other Design and Implementation Details}
\mypara{Criteria for the knowledge base entry selection.}
We rank knowledge-base entries by five criteria: \textbf{identifier stability}, favoring canonical exported APIs, JNI bindings, standardized extensions, and documented metadata keys over sample-specific helpers; \textbf{semantic directness}, requiring a clear mapping to one Recovery Graph node; \textbf{distinctiveness}, preferring identifiers whose presence strongly indicates the target framework and minimizes false positives; \textbf{static observability}, requiring that the identifier can be recovered from DEX code, native symbols or registration tables, packaged artifacts, or configuration metadata; and \textbf{framework coverage}, prioritizing entries used across architectures and deployments rather than optional model-specific features. 
Function entries receive additional weight when their arguments or return values expose graph-relevant references, such as model paths, tokenizer objects, generator contexts, token sequences, or decoded text, which can seed runtime reference propagation. We prioritize entries supported by official framework headers, bindings, parsers, schemas, or documentation. The selected top entries therefore maximize reliable static detection, Recovery Graph coverage, and effectiveness for subsequent instrumentation.


\mypara{Runtime Event Types.}
\sysname defines a compact set of runtime event types to capture observations that are necessary for reconstructing reference propagation while remaining independent of individual LLM frameworks and Android applications. We select an event type when it satisfies three criteria: (1) \textbf{direct observability}, meaning that the event can be generated reliably from Java, JNI, native, file-system, or metadata instrumentation; (2) \textbf{propagation relevance}, meaning that the event can introduce, consume, transform, or terminate a runtime reference; and (3) \textbf{semantic minimality}, meaning that events with equivalent propagation semantics are represented by a common type rather than framework- or API-specific variants. For example, Java, JNI, and native function executions all use \texttt{code\_enter} and \texttt{code\_leave}, while the concrete execution layer is retained separately in the instrumentation metadata. Similarly, \texttt{read} and \texttt{pread64} are represented as \texttt{file\_read}, with the concrete API recorded as an event attribute. Instrumentation-status events are included to distinguish successful hook installation and unsupported or unresolved observation points from the absence of execution.

\begin{table*}[!h]
\centering
\small
\caption{Runtime observation event types.}
\label{tab:runtime-events}
\resizebox{0.7\textwidth}{!}{%
\begin{tabular}{lll}
\toprule
\textbf{Category} & \textbf{Event type} & \textbf{Runtime observation} \\
\midrule

\multirow{3}{*}{Instrumentation}
& \texttt{instrumentation\_ready}
& Instrumentation point was successfully installed \\
&
\texttt{instrumentation\_error}
& Instrumentation point could not be installed or executed \\
&
\texttt{metadata\_watch\_pending}
& Metadata candidate is known, but its concrete accessor has not yet been instrumented \\
\midrule

\multirow{3}{*}{Code}
& \texttt{code\_enter}
& Entry to an instrumented Java, JNI, or native function \\
&
\texttt{code\_leave}
& Normal return from an instrumented function \\
&
\texttt{code\_throw}
& Instrumented function terminates through an exception or error \\
\midrule

\multirow{4}{*}{File}
& \texttt{file\_open}
& File path is opened and associated with a descriptor or handle \\
&
\texttt{file\_read}
& Data is transferred from a file descriptor into a buffer \\
&
\texttt{file\_mmap}
& File-backed region is mapped into memory \\
&
\texttt{file\_close}
& File descriptor or handle is released \\
\midrule

Metadata
& \texttt{metadata\_access}
& Instrumented parser or accessor reads a metadata key or value \\
\bottomrule
\end{tabular}%
}
\end{table*}

\mypara{Reference Correlation and Capture Types.}
Reference correlation operates over the runtime values carried by these events. To avoid introducing a second type system, \sysname uses the same normalized value vocabulary as \texttt{capture\_spec} in the Candidate Index. A capture type therefore has two related roles: during Instrumentation Set Generation, it specifies how an argument or return value should be observed; during Reference Propagation, it determines how the observed value is normalized and compared with values appearing in other events. We select capture types according to runtime identity and propagation semantics rather than language-specific declared types. Values receive distinct types when they require different identity or correlation rules, for example, file descriptors must be tracked across \texttt{open/read/close} lifetimes, native pointers by address and memory range, and Java objects by runtime object identity. Conversely, implementation-specific types that do not change propagation semantics are normalized into the same category. This shared representation allows a value captured at one instrumentation point to be matched directly with a value consumed at another.

\begin{table}[!h]
\centering
\small
\caption{Reference correlation semantics for each \texttt{capture\_spec} type.}
\label{tab:capture-spec-types}
\resizebox{\columnwidth}{!}{%
\begin{tabular}{ll}
\toprule
\textbf{\texttt{capture\_spec}} & \textbf{Meaning in reference correlation} \\
\midrule
\texttt{file\_path} &
Filesystem or packaged-resource path identifying an artifact \\
\texttt{file\_descriptor} &
File descriptor / handle used to track subsequent file operations \\
\texttt{native\_pointer} &
Native address referring to an object, context, or runtime state \\
\texttt{java\_object} &
Java/Kotlin runtime object reference \\
\texttt{jni\_reference} &
JNI local/global reference crossing the Java--native boundary \\
\texttt{buffer} &
Memory buffer or mapped memory region, represented by address/range \\
\texttt{string} &
String-valued runtime parameter, such as configuration or decoded text \\
\texttt{scalar} &
Primitive numeric, Boolean, enum-like, or other scalar value \\
\bottomrule
\end{tabular}%
}
\end{table}

\subsection{More Discussions}

\mypara{Economic Implications of LLM Leakage} 
While applications may use open-source LLM frameworks, their deployed models are often proprietary; we observed only 7.8\% of the extracted models to be verified as public. 
Model extraction compromises the sustainability of on-device LLM. 
Besides the financial loss of millions of dollars from model training and maintaining~\cite{sun2021mind}, model vendors lose the revenue from user subscription fees. For example, \textit{Anonymous App 1} charges a one-time fee of \$19.99, \textit{Anonymous App 2} charges \$0.99/monthly or \$9.99/yearly. These apps have been downloaded over 5k times.
In both cases, we were able 
to extract the deployed LLMs directly from the applications, and use the models for further analysis. 
These observations highlight a gap between current deployment 
practices and protection mechanisms. From a software engineering 
perspective, we suggest stronger integration of 
model protection, licensing enforcement, and runtime access 
control within mobile AI deployment pipelines.

\mypara{Deployment-time Optimization and Defense} 
Our analysis shows that nearly all mobile applications deploying on-device LLMs adopt optimization techniques such as quantization, lightweight runtimes, or model partitioning to meet mobile resource constraints. However, security considerations remain limited. Most apps rely only on dynamic model loading or minor obfuscation, which provides little protection against dynamic model extraction. Lightweight protections, including encrypted model assets, secure loading pipelines, and hardware-assisted isolation using TEEs, could substantially increase the difficulty of recovering model parameters~\cite{costan2016sgx,tramer2019slalom,hunt2018chiron}. 
Our mitigation prototype demonstrates that selectively protecting extraction-sensitive components inside TEEs can improve security while maintaining moderate performance overhead. In addition, hybrid inference architectures already observed in practice may provide an additional layer of protection. For example, some applications deploy lightweight on-device models for latency-sensitive tasks (e.g., face detection) while offloading computationally intensive generation tasks to the cloud. Such split-computing designs limit the amount of sensitive model logic stored on the device. Similarly, mixture-of-experts (MoE) routing architectures can dynamically select between local and cloud models, reducing both exposure of proprietary model components and the risk of full model extraction~\cite{tramer2019slalom,hunt2018chiron,kang2017neurosurgeon,fedus2021switch}.

\mypara{Standardized Protection for Mobile LLM} 
Our findings highlight three actionable priorities for the broader mobile-AI ecosystem. 
\textbf{Tooling.} Developers need accessible tools to audit model exposure, security posture, and fairness. Future work should consider providing cross-runtime auditors that understand LLM/VLM artifacts (e.g., GGUF, TFLite, ONNX), quantization, and side-loading. These could be extended from ModelXRay~\cite{sun2021mind}, AdvDroid~\cite{deng2022understanding}, and DeMistify~\cite{demistify2024} to parse model manifests, verify attestation logs, and surface usage/risk metrics, with CLI and CI integrations for developers. 
\textbf{Defense.} Research on model obfuscation~\cite{sun2020shadownet}, encrypted inference, and TEE-based shielding~\cite{tramer2019slalom, zhang2024no} should be adapted for mobile LLM workloads, particularly through partitioned inference, quantization-aware protections (e.g., INT4/INT8–compatible), and hardened key management, rate limiting, and watermarking. 
\textbf{Transparency.} Platforms such as Google Play and the Samsung Galaxy Store could require 
store-level, machine-readable metadata for apps using on-device foundation models, covering model identity/provenance (hash, version, license), inference locality (on-device vs. cloud, split points), and declared protection mechanisms and update policies. These will facilitate independent auditing and reproducibility.

\end{document}